\documentclass[aip,amsmath,amssymb,reprint]{revtex4-1}
\usepackage{graphicx}
\usepackage{dcolumn}
\usepackage{bm}
\usepackage{xcolor}
\usepackage[utf8]{inputenc}
\usepackage[T1]{fontenc}
\usepackage{mathptmx}
\usepackage{etoolbox}
\usepackage{url}
\newif\iftodo \todotrue

\makeatletter
\def\@email#1#2{%
 \endgroup
 \patchcmd{\titleblock@produce}
  {\frontmatter@RRAPformat}
  {\frontmatter@RRAPformat{\produce@RRAP{*#1\href{mailto:#2}{#2}}}\frontmatter@RRAPformat}
  {}{}
}%
\makeatother
\begin{document}
\title{Spatial frequency multiplexing for wavefront retrieval}
\author{P. S. Karavelas\textsuperscript{*}}
 \email{pkaravelas@physics.uoc.gr}
 \affiliation{Department of Physics, School of Science, Westlake University, Hangzhou 310000, China}
 \affiliation{Department of Physics, University of Crete, Heraklion 70013, Crete, Greece}
  \affiliation{IESL and Center for Quantum Science and Technologies, FORTH, 70013 Heraklion, Greece}
\author{A. K. Spiliotis}
 \affiliation{Department of Physics, School of Science, Westlake University, Hangzhou 310000, China}
\author{P. G. Savvidis}
 \affiliation{Department of Physics, School of Science, Westlake University, Hangzhou 310000, China}
 \affiliation{IESL and Center for Quantum Science and Technologies, FORTH, 70013 Heraklion, Greece}
\begin{abstract}



Spatial light modulators (SLMs) can both measure and correct optical aberrations in situ, yet the aberrations they compensate can drift with temperature and mechanical relaxation, thus calibration must be fast enough to be repeated between experiments. Same-path interferometry, in which probe apertures on the SLM interfere with a reference aperture, offers interferometric accuracy without an external reference arm or active stabilization, but this requires one image per displayed aperture, making the method impractically slow. Here, we accelerate this process by multiplexing multiple apertures/probes in a single camera image. Each reference-probe pair writes a fringe pattern at a distinct spatial frequency given by their separation, allowing the extraction of the amplitude and phase information of many wavefront points on a single Fourier transform.  Subsequently, a second image recorded with a $\pi$-phase-shifted reference cancels all probe-to-probe crosstalk exactly, rendering the number of apertures per frame limited only by the resolution of the Fourier plane. Our method shortens the duration of the calibration process by more than an order of magnitude, with negligible loss in accuracy, as demonstrated by restoring the point-spread function and intensity profile of a vortex beam.

\end{abstract}
\maketitle

Aberration compensation is central to many applications, including optical tweezers \cite{wulff2006aberration}, microscopy \cite{sheppard1991aberration, colomb2006total}, holographic atom traps\cite{Zupancic2016, Schroff2023}, astronomy \cite{beckers1993adaptive, davies2012adaptive}, polariton condensates \cite{barrat2024qubit} and photonic computing \cite{Karavelas2026}. Some of them require a single accurate calibration of a static setup, others a fast and repeated one because the aberrations alter.
Spatial light modulators (SLMs) can not only measure the wavefront in situ, but also compensate optical aberrations and fully program the structure of light. Accurate wavefront retrieval nevertheless remains an open problem. A number of complementary approaches have been developed, each with its own strengths. Dedicated sensors such as the Shack--Hartmann sensor \cite{PlattShack2001} are fast, but they sit in a separate arm and miss the aberrations of the path between the SLM and the target plane. Sensorless feedback loops between the SLM and a camera optimize the coefficients of a polynomial basis, Zernike polynomials for circular pupils \cite{Zernike1934,Noll1976} or Legendre polynomials for square and rectangular pupils \cite{MahajanDai2007,LegendreSquare}, while image-based methods infer the aberration from the distortion of a known beam such as an optical vortex \cite{Jesacher2007}. Interferometric methods \cite{xun2004phase} give the most accurate phase profile, but their external reference arm makes them sensitive to thermal drifts and vibrations and usually requires active stabilization, which is why they are often avoided. Same-path interferometry removes this obstacle. Apertures displayed on the SLM interfere with a reference aperture on the same device, so all beams travel through the same optics, common fluctuations cancel, and interferometric accuracy is reached with a simple setup \cite{Zupancic2016, Schroff2023}.
 
\begin{figure}[t]
\centering\includegraphics[width=\columnwidth]{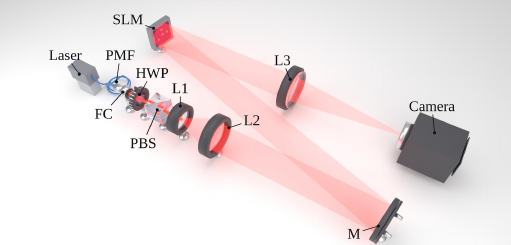}
\caption{Experimental setup. A single-mode (TEM$_{00}$) laser  is coupled into a polarization-maintaining fiber  and collimated by a fiber collimator. A half-wave plate and a polarizing beam splitter  set the polarization and the power, and lenses L1 and L2 expand the beam, which is reflected by the mirror M onto the SLM. Lens L3 forms the Fourier plane of the SLM on the CMOS camera, which records the first diffraction order of the gratings displayed on the open apertures (here a reference and three probes).}
\label{fig:setup}
\end{figure}

In this scheme, the SLM plane is divided into a square grid of apertures, one of which serves as the reference, and the resulting interference fringes between every other aperture and the reference are recorded on a camera. Each interferogram gives the local amplitude and phase, and together they reconstruct the full wavefront without an external beam or active stabilization. This comes at the cost of acquisition speed. 
Because only one aperture is read per frame, hundreds to thousands of images are required, a number that grows with the resolution of the map, so a full calibration takes tens of minutes. Over this time the optical system may drift, so that apertures measured at different times no longer sample the same wavefront. Here, we increase the information extracted from each camera frame by retrieving the amplitude and phase of multiple apertures simultaneously, so that the whole wavefront is captured within a short time interval.
\begin{figure*}[!t]
\centering\includegraphics[width=0.85\textwidth]{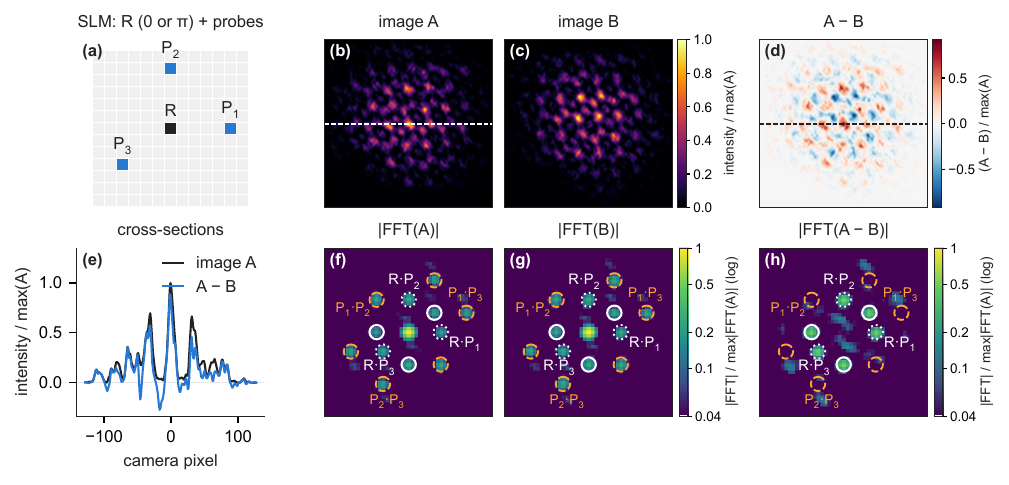}
\caption{Crosstalk elimination for a reference aperture R and three probe apertures P1--P3 (a). (b), (c) Camera images with the reference at phase $0$ and $\pi$, and (d) their difference. (e) Cross-sections of (b) and (d) along the dashed lines. (f)--(h) Magnitude of the Fourier transform of (b)--(d) on a logarithmic scale: in the single images all reference--probe and probe--probe peaks are present, whereas in the difference only the reference--probe peaks remain. White circles dotted and solid: reference–probe peaks and their mirrors; orange dashed circles: probe–probe peaks. }
\label{fig:principle}
\end{figure*}

The main idea is to extract the fringe information in the frequency domain of the camera interferograms, using discrete Fourier transform. Each reference--probe pair produces a peak at a spatial frequency set by the separation of the two apertures, and the complex value of the peak gives the amplitude and phase of the probe~\cite{Takeda1982, Macy1983, Bone1986}. Opening several probes at once multiplexes them in spatial frequency, but every pair of probes then also interferes and adds crosstalk peaks. This crosstalk poses a limitation to a previous Fourier-based approach to a few apertures per frame~\cite{Leszczynski2016}. We remove this limitation with the two-measurement subtraction method~\cite{sakellariou2025encoding}, which selects the reference-probe frequencies, by eliminating all probe to probe crosstalk frequency peaks and DC self-interference terms. This allows the number of apertures per frame to increase until it reaches the resolution limit of the frequency plane.

The experimental setup is shown in Fig.~\ref{fig:setup}. Light from a single-mode laser at 810~nm is coupled to a polarization-maintaining fiber (PMF) then is collimated by a fiber collimator (FC). Its polarization and power are set by the combination of a half-wave plate (HWP) and a polarization beam splitter (PBS), before it is expanded using the lenses L1 ($f=-20$~mm) and L2 ($f=300$~mm), to illuminate the SLM (Hamamatsu X13138) after getting reflected by the mirror M. Lens L3 ($f=300$~mm) maps the SLM field onto the camera (Hamamatsu ORCA-Quest) by applying the Fourier transform. The SLM displays a blazed grating on every open aperture, and the camera records the resulting interference fringes at the first diffraction order.

Following the approach of Schroff et al.~\cite{Schroff2023}, we consider a square grid of macropixels (apertures) of side $L$ on the SLM, centred at $\mathbf r_n=(x_n,y_n)$. Open apertures carry a blazed grating that sends their light to the first diffraction order whereas closed apertures are flat and do not contribute ($A_n=0$). The wave vector $\mathbf k$ on the camera is measured with respect to the center of the first-order spot, so that the grating does not appear in the retrieved phase. Each aperture is considered a normalized rectangular function, $\delta_L(x)=L^{-1}\,\mathrm{rect}(x/L)$, and the SLM field is
\begin{equation}
  E(\mathbf r)=\sum_{n}A_n e^{i\theta_n}\,\delta_L(x-x_n)\,\delta_L(y-y_n).
  \label{eq:field}
\end{equation}
 A lens of focal length $f$ maps this field onto the camera, by applying the Fourier transform to the field. The optical field on the camera plane is then given by 
\begin{equation}
  \tilde E(\mathbf k)=\mathrm{sinc}\!\Bigl(\frac{k_xL}{2}\Bigr)\mathrm{sinc}\!\Bigl(\frac{k_yL}{2}\Bigr)\sum_{n}A_n e^{i\theta_n}\,e^{i\mathbf k\cdot\mathbf r_n},
  \label{eq:camerafield}
\end{equation}
where the camera records the intensity $I=|\tilde E|^2$,
\begin{equation}
  I(\mathbf k)=\mathcal E(\mathbf k)\sum_{m,n}A_mA_n\cos\!\bigl[\theta_m-\theta_n+\mathbf k\cdot(\mathbf r_m-\mathbf r_n)\bigr],
  \label{eq:intensity}
\end{equation}
with the common envelope $\mathcal E(\mathbf k)=\mathrm{sinc}^2(k_xL/2)\,\mathrm{sinc}^2(k_yL/2)$. Every pair of open apertures $(m,n)$ therefore writes a cosine fringe on the camera, whose spatial frequency is set by the separation $\mathbf r_m-\mathbf r_n$ and whose phase is $\theta_m-\theta_n$. Taking the Fourier transform of the image with respect to $\mathbf k$ gives exactly
\begin{equation}
  \mathcal F[I](\mathbf s)=\sum_{m,n}A_mA_n\,e^{i(\theta_m-\theta_n)}\,
  \mathcal W\bigl(\mathbf s-(\mathbf r_m-\mathbf r_n)\bigr),
  \label{eq:peaks}
\end{equation}
where $\mathcal W(\mathbf s)=\int d^2k\,\mathcal E(\mathbf k)\,e^{i\mathbf k\cdot\mathbf s}$ is the envelope transform, which results in

\begin{equation}
  \mathcal W(\mathbf s)=\Bigl(\frac{2\pi}{L}\Bigr)^{2}\Lambda\!\Bigl(\frac{s_x}{L}\Bigr)\Lambda\!\Bigl(\frac{s_y}{L}\Bigr),
  \quad \Lambda(u)=\max(1-|u|,0),
  \label{eq:W}
\end{equation}
a triangle of full width $2L$ with $\mathcal W(\mathbf 0)=(2\pi/L)^2$. Thus, each pair of apertures produces a peak at $\mathbf s=\mathbf r_m-\mathbf r_n$ of complex amplitude $\mathcal W(\mathbf 0) A_mA_n e^{i(\theta_m-\theta_n)}$ (its mirror at $-\mathbf s$ carries the complex conjugate). 


For the retrieval, a reference aperture $R$ with known $A_R,\theta_R$ is kept open together with a set of $K$ probe apertures $j$. Without further steps, the image contains all $\sim K^2/2$ probe--probe fringes in addition to the $K$ useful reference--probe fringes, and they overlap in the Fourier transform. Following the ancilla methodology~\cite{sakellariou2025encoding}, a second image is recorded with the reference retarded by $\pi$. The terms between two probes are identical in both images, as are the background and the self-terms, whereas every reference--probe fringe changes sign. The difference is
\begin{equation}
  I_0-I_\pi=4\,\mathcal E(\mathbf k)\sum_{j}A_RA_j\cos\!\bigl[\theta_R-\theta_j+\mathbf k\cdot(\mathbf r_R-\mathbf r_j)\bigr].
  \label{eq:difference}
\end{equation}
It contains only the reference--probe fringes for any number and arrangement of probes, and their fringe amplitude is twice that of a single image. In its Fourier transform probe $j$ gives one peak at $\mathbf s_j=\mathbf r_R-\mathbf r_j$ (and its mirror), of amplitude $C_j=2 \mathcal W(\mathbf 0) A_RA_j\,e^{i(\theta_R-\theta_j)}$, so that
\begin{equation}
  A_j=\frac{|C_j|}{2 \mathcal W(\mathbf 0) A_R},\qquad
  \theta_j=\theta_R-\arg C_j .
  \label{eq:readout}
\end{equation}
The subtraction therefore removes all probe--probe crosstalk and keeps only the reference--probe frequencies, so that the number of probes per frame can be increased up to the resolution limit of the Fourier plane. Peaks can be read independently as long as no two probe vectors $\mathbf r_j-\mathbf r_R$ are equal or opposite. Figure~\ref{fig:principle}(a) illustrates the procedure for a reference aperture and three probes.

\begin{figure}[!b]
\centering\includegraphics[width=1\columnwidth]{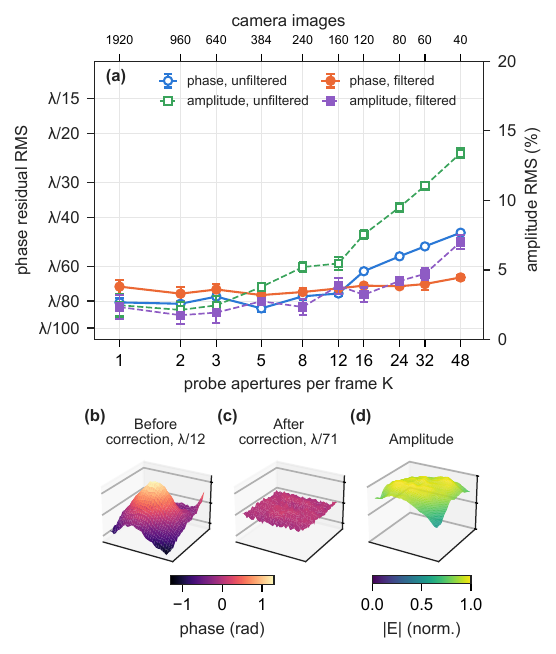}
\caption{(a) Phase residual RMS (left axis, in units of $\lambda$) of the retrieved map versus the number of probe apertures per frame $K$, for the unfiltered and Lanczos-filtered masks, with the corresponding number of camera images in the two-step scheme on the top axis. Amplitude RMS relative to the $K = 1$ map (right axis, \%, the $K = 1$ point is the repeat to repeat scatter).(b) Aberration of the optical system before correction ($\lambda/12$) (c) residual after correction with the filtered $K=1$ map ($\lambda/71$) and (d) its amplitude.}
\label{fig:flatness}
\end{figure}

Figures~\ref{fig:principle}(b) and \ref{fig:principle}(c) show the two interferograms, recorded with the reference at phase $0$ and $\pi$. Their difference removes the zero-frequency (DC) component of the Fourier transform and all probe-probe interference. Figure~\ref{fig:principle}(e) compares a cross-section of a single image with that of the difference, along the dashed
lines in Figs.~\ref{fig:principle}(b) and \ref{fig:principle}(d). The magnitude of the Fourier transform of the single images [Figs.~\ref{fig:principle}(f) and \ref{fig:principle}(g)] contains all pair frequencies, whereas after the subtraction [Fig.~\ref{fig:principle}(h)] only the reference--probe frequencies remain.

Eliminating probe--probe crosstalk allows multiple apertures to be measured simultaneously. Figure~\ref{fig:flatness}(a) shows the number of camera images needed for a full map as a function of the number of probe apertures $K$ per frame. For $K=1$, there is no probe--probe crosstalk, so the conjugate reference frame is not needed and a full map requires 960 frames rather than 1920. For $K>1$ the two-frame scheme is required, so the speedup scales as $K/2$ and reaches a factor of 24 at $K=48$, where only 40 frames are needed and the acquisition time drops from about 16~min to 46~s. The Fourier plane, however, has finite resolution. As more apertures share a frame, the peaks move closer together and each fringe receives a smaller share of the camera's dynamic range and therefore the retrieval error grows. To quantify the accuracy at each $K$, we correct the SLM with the map retrieved at that $K$ and measure the RMS of the residual phase, averaged over repeated measurements [Fig.~\ref{fig:flatness}(a)].
 
We compare two cases, the first is the unfiltered retrieved mask and in the second we apply a Lanczos filtering~\cite{lanczos1938trigonometric}. Without the filter, the residual stays at about $\lambda/75$--$\lambda/85$ up to $K\approx12$ and then grows, reaching about $\lambda/45$ at $K=48$; the amplitude RMS also grows over this range, from $2.5\%$ at $K=1$ to $13.4\%$ at $K=48$. With the filtered mask the residual stays at about $\lambda/66$--$\lambda/76$ for all $K$. Additionally, with a
read-out smoothing \cite{Schroff2023}, the amplitude RMS stays around $4\%$ up to $K=24$, reaching $7.0\%$ at $K=48$. The filter therefore costs a small amount of accuracy at low $K$ but removes most of the degradation at high $K$, so that $48$ apertures per frame give close to the same filtered accuracy as one ($\lambda/66$ vs $\lambda/71$). Figure~\ref{fig:flatness}(d) shows the amplitude retrieved with $K=1$, which follows the beam profile on the SLM.

\begin{figure*}[!t]
\centering\includegraphics[width=0.9\textwidth]{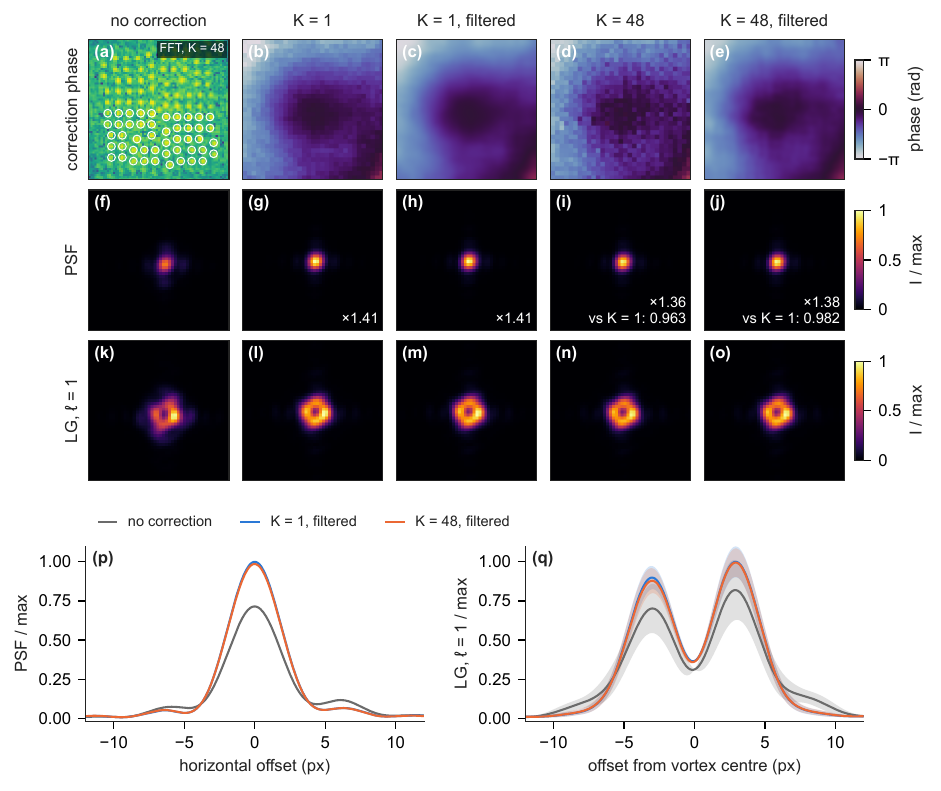}
\caption{ Correction of the PSF and of an LG beam ($\ell=1$), recorded on the camera. Rows: correction phase, PSF, LG beam. Columns: no correction, $K=1$, $K=1$ filtered, $K=48$, $K=48$ filtered. (a) $|\mathrm{FFT}(A-B)|$ of one $K = 48$ frame (log scale), circles mark the $48$ read-out peaks. (p), (q) Horizontal cross-sections of the PSF and of the LG beam, where for the LG beam the cross-section is averaged over $18$ angles and the shaded band is the standard deviation. The factors $\times1.41$ etc. give the PSF peak gain relative to no correction,
“vs $K = 1$” the ratio of the PSF peak to that of the $K = 1$ PSF with the same filter.}
\label{fig:correction}
\end{figure*}

To test the precision of our wavefront correction, we generate a Laguerre--Gaussian (LG) beam with azimuthal index $\ell=1$. Its ring-shaped intensity and dark core are highly sensitive to aberrations and therefore provide a stringent test of aberration compensation~\cite{Jesacher2007, Zupancic2016}. Similarly, we measure and compare the point-spread function (PSF). We compare five cases: no correction, correction from the single-aperture map ($K=1$) and from the map retrieved with $K=48$ apertures per frame, each with and without filtering (Fig.~\ref{fig:correction}). Without correction, the PSF is broadened and the LG ring is distorted. Corrections retrieved with $K=1$ and $K=48$, with or without filtering, both restore the ring and increase the PSF peak intensity by a factor of $1.41$ for $K=1$ and $1.36$--$1.38$ for $K=48$. The $K = 48$ PSF peak reaches $0.982$ of the $K = 1$ peak, and the normalized overlap of the two PSFs is $0.995$, showing that retrieval with $48$ apertures per frame reproduces the single-aperture correction.

In summary, we have introduced spatial-frequency multiplexing for in situ wavefront retrieval with an SLM. A two-image phase-step scheme removes all inter-aperture crosstalk exactly, so that many apertures are read from a single Fourier transform and the number of camera images falls from $N$ to $2N/K$ for $N$ apertures. The method combines fast retrieval with same-path interferometry, while keeping the accuracy close to that of the single-aperture measurement ($\sim\lambda/66$ against $\lambda/71$) and reducing the acquisition from 960 to 40 images (about $16$ min to $46$~s). The scheme could enable frequent in situ recalibration of spatial modulators between experiments. The advantage is expected to scale with the lattice size, for example, a $48\times48$ lattice at $K=48$ would need $96$ images (two per set of $48$ probes) instead of $2304$. This scalability is particularly relevant for photonic computing platforms built on large SLM arrays, such as spatial photonic Ising machines, where the computation itself depends on precise, frequently calibrated phase control across thousands of apertures~\cite{Karavelas2026}.

\begin{acknowledgments}

P.G.S. acknowledges financial support from the Quantum Science and Technology-National Science and Technology Major Project (2023ZD0300300), the Innovation Resource Allocation of Westlake University-Zhejiang Provincial Natural Science Foundation of China under Grant No. XHD24A2401, and the Westlake University project No. 102510036022301. P.G.S. and P.S.K. acknowledge support from Horizon EIC 2022 Pathfinder Challenges 01 grant HEISINGBERG (101114978); We thank Nikolaos Pitanios for technical assistance with the experimental setup. \\

\end{acknowledgments}

\section*{Conflict of Interest}
The authors have no conflicts to disclose.


\section*{Author Contributions}
Conceptualization (equal), P.S.K., A.K.S. and P.G.S.;
Methodology, Software, Investigation, Formal analysis and Writing -- original draft (lead), P.S.K.;
Investigation (supporting), A.K.S.; Supervision (lead), P.G.S.; review \& editing, P.G.S. and A.K.S. (equal).

\section*{Data Availability}
The data that support the findings of this study are available from the corresponding author upon reasonable request.

\bibliography{refs}

@article{PlattShack2001,
  author  = {Platt, Ben C. and Shack, Roland},
  title   = {History and Principles of {Shack-Hartmann} Wavefront Sensing},
  journal = {Journal of Refractive Surgery},
  volume  = {17},
  number  = {5},
  pages   = {S573--S577},
  year    = {2001},
  doi     = {10.3928/1081-597X-20010901-13}
}

@article{Zernike1934, author={Zernike, F.}, title={Beugungstheorie des Schneidenverfahrens und seiner verbesserten Form, der Phasenkontrastmethode}, journal={Physica}, volume={1}, pages={689--704}, year={1934}, doi={10.1016/S0031-8914(34)80259-5}}

@article{Noll1976, author={Noll, Robert J.}, title={Zernike polynomials and atmospheric turbulence}, journal={J. Opt. Soc. Am.}, volume={66}, number={3}, pages={207--211}, year={1976}, doi={10.1364/JOSA.66.000207}}

@article{MahajanDai2007, author={Mahajan, Virendra N. and Dai, Guang-ming}, title={Orthonormal polynomials in wavefront analysis: analytical solution}, journal={J. Opt. Soc. Am. A}, volume={24}, number={9}, pages={2994--3016}, year={2007}, doi={10.1364/JOSAA.24.002994}}

@article{LegendreSquare,
  author  = {Ye, Jingfei and Gao, Zhishan and Wang, Shuai and Cheng, Jinlong and Wang, Wei and Sun, Wenqing},
  title   = {Comparative assessment of orthogonal polynomials for wavefront reconstruction over the square aperture},
  journal = {J. Opt. Soc. Am. A},
  volume  = {31},
  number  = {10},
  pages   = {2304--2311},
  year    = {2014},
  doi     = {10.1364/JOSAA.31.002304}
}

@article{Zupancic2016,
  author  = {Zupancic, Philipp and Preiss, Philipp M. and Ma, Ruichao and Lukin, Alexander and Tai, M. Eric and Rispoli, Matthew and Islam, Rajibul and Greiner, Markus},
  title   = {Ultra-precise holographic beam shaping for microscopic quantum control},
  journal = {Optics Express},
  volume  = {24},
  number  = {13},
  pages   = {13881--13893},
  year    = {2016},
  doi     = {10.1364/OE.24.013881},
  eprint  = {1604.07653},
  archivePrefix = {arXiv}
}

@article{Schroff2023,
  author  = {Schroff, Paul and La Rooij, Arthur and Haller, Elmar and Kuhr, Stefan},
  title   = {Accurate holographic light potentials using pixel crosstalk modelling},
  journal = {Scientific Reports},
  volume  = {13},
  pages   = {3252},
  year    = {2023},
  doi     = {10.1038/s41598-023-30296-6},
  eprint  = {2212.10507},
  archivePrefix = {arXiv}
}

@article{Takeda1982,
  author  = {Takeda, Mitsuo and Ina, Hideki and Kobayashi, Seiji},
  title   = {Fourier-transform method of fringe-pattern analysis for computer-based topography and interferometry},
  journal = {Journal of the Optical Society of America},
  volume  = {72},
  number  = {1},
  pages   = {156--160},
  year    = {1982},
  doi     = {10.1364/JOSA.72.000156}
}

@article{Macy1983,
  title={Two-dimensional fringe-pattern analysis},
  author={Macy Jr, William W},
  journal={Applied Optics},
  volume={22},
  number={23},
  pages={3898--3901},
  year={1983},
  publisher={Optical Society of America}
}

@article{Bone1986,
  title={Fringe-pattern analysis using a 2-D Fourier transform},
  author={Bone, Donald J and Bachor, H-A and Sandeman, R John},
  journal={Applied Optics},
  volume={25},
  number={10},
  pages={1653--1660},
  year={1986},
  publisher={Optical Society of America}
}

@article{Leszczynski2016,
  author  = {Leszczy{\'n}ski, Adam and Wasilewski, Wojciech},
  title   = {Calibration of wavefront distortion in light modulator setup by {Fourier} analysis of multibeam interference},
  journal = {Journal of the Optical Society of America A},
  volume  = {33},
  number  = {4},
  pages   = {683--688},
  year    = {2016},
  doi     = {10.1364/JOSAA.33.000683},
  eprint  = {1512.06749},
  archivePrefix = {arXiv}
}

@article{sakellariou2025encoding,
  title={Encoding arbitrary Ising Hamiltonians on spatial photonic Ising machines},
  author={Sakellariou, Jason and Askitopoulos, Alexis and Pastras, Georgios and Tsintzos, Symeon I},
  journal={Physical Review Letters},
  volume={134},
  number={20},
  pages={203801},
  year={2025},
  publisher={APS}
}

@article{Jesacher2007,
  title={Wavefront correction of spatial light modulators using an optical vortex image},
  author={Jesacher, A and Schwaighofer, A and F{\"u}rhapter, S and Maurer, C and Bernet, S and Ritsch-Marte, M},
  journal={Optics Express},
  volume={15},
  number={9},
  pages={5801--5808},
  year={2007},
  publisher={Optical Society of America}
}

@misc{Karavelas2026,
  author        = {Karavelas, P. S. and Karanikolopoulos, D. and Mouchliadis, L. and Spiliotis, A. K. and Pitanios, N. L. and Gentilini, S. and Veraldi, D. and Charlesworth, P. and Pierangeli, D. and Sakellariou, J. and Berloff, N. G. and Tsintzos, S. I. and Conti, C. and Savvidis, P. G.},
  title         = {Precision {Hamiltonian} Encoding in Full-Aperture Spatial Photonic {Ising} Machines},
  year          = {2026},
  eprint        = {2602.13714},
  archivePrefix = {arXiv}
}

@article{wulff2006aberration,
  title={Aberration correction in holographic optical tweezers},
  author={Wulff, Kurt D and Cole, Daniel G and Clark, Robert L and DiLeonardo, Roberto and Leach, Jonathan and Cooper, Jon and Gibson, Graham and Padgett, Miles J},
  journal={Optics Express},
  volume={14},
  number={9},
  pages={4169--4174},
  year={2006},
  publisher={Optical Society of America}
}

@article{sheppard1991aberration,
  title={Aberration compensation in confocal microscopy},
  author={Sheppard, Colin JR and Gu, Min},
  journal={Applied Optics},
  volume={30},
  number={25},
  pages={3563--3568},
  year={1991},
  publisher={Optical Society of America}
}

@article{colomb2006total,
  title={Total aberrations compensation in digital holographic microscopy with a reference conjugated hologram},
  author={Colomb, Tristan and K{\"u}hn, Jonas and Charri{\`e}re, Florian and Depeursinge, Christian and Marquet, Pierre and Aspert, Nicolas},
  journal={Optics Express},
  volume={14},
  number={10},
  pages={4300--4306},
  year={2006},
  publisher={Optical Society of America}
}

@article{barrat2024qubit,
  title={Qubit analog with polariton superfluid in an annular trap},
  author={Barrat, Joris and Tzortzakakis, Andreas F and Niu, Meng and Zhou, Xiaoqing and Paschos, Giannis G and Petrosyan, David and Savvidis, Pavlos G},
  journal={Science Advances},
  volume={10},
  number={43},
  pages={eado4042},
  year={2024},
  publisher={American Association for the Advancement of Science}
}

@article{beckers1993adaptive,
  title={Adaptive optics for astronomy-Principles, performance, and applications},
  author={Beckers, Jacques M},
  journal={Annual Review of Astronomy and Astrophysics. Vol. 31 (A94-12726 02-90), p. 13-62.},
  volume={31},
  pages={13--62},
  year={1993}
}

@article{davies2012adaptive,
  title={Adaptive optics for astronomy},
  author={Davies, Richard and Kasper, Markus},
  journal={Annual Review of Astronomy and Astrophysics},
  volume={50},
  number={1},
  pages={305--351},
  year={2012},
  publisher={Annual Reviews}
}

@article{xun2004phase,
  title={Phase calibration of spatially nonuniform spatial light modulators},
  author={Xun, Xiaodong and Cohn, Robert W},
  journal={Applied Optics},
  volume={43},
  number={35},
  pages={6400--6406},
  year={2004},
  publisher={Optical Society of America}
}

@article{lanczos1938trigonometric,
  title={Trigonometric interpolation of empirical and analytical functions},
  author={Lanczos, Cornelius},
  journal={Journal of Mathematics and Physics},
  volume={17},
  number={1-4},
  pages={123--199},
  year={1938},
  publisher={Wiley Online Library}
}
\bibliographystyle{aipnum4-1}
\end{document}